\documentclass[conference]{IEEEtran}
\IEEEoverridecommandlockouts
\usepackage{cite}
\usepackage{amsmath,amssymb,amsfonts}
\usepackage{algorithmic}
\usepackage{graphicx}
\usepackage{textcomp}
\usepackage{xcolor}
\def\BibTeX{{\rm B\kern-.05em{\sc i\kern-.025em b}\kern-.08em
    T\kern-.1667em\lower.7ex\hbox{E}\kern-.125emX}}
\usepackage{booktabs}
\usepackage{array}
\usepackage{url}
\newcommand{\cyc}{\,cycles}
\newcommand{\code}[1]{\texttt{#1}}

\begin{document}

\title{Characterizing GPU Inter-SM Synchronization in Fused LLM Inference}

\author{
Siamak Biglari\\
Department of Computer Science and Engineering\\
University of North Texas\\
Denton, TX, USA\\
\texttt{KhoaHo@my.unt.edu}
\and
Hui Zhao\\
Department of Computer Science and Engineering\\
University of North Texas\\
Denton, TX, USA\\
\texttt{hui.zhao@unt.edu}
}
\maketitle
\thispagestyle{plain}
\pagestyle{plain}

\begin{abstract}
Thread block clusters and distributed shared memory let the streaming multiprocessors (SMs) of NVIDIA Hopper and Blackwell GPUs exchange data directly. With kernel fusion, LLM inference systems now pass results from SM to SM inside one kernel. Using microbenchmarks and three open-source LLM inference systems, we measure what synchronization between SMs costs on an H100 and a B200 and how much of LLM decode it takes. Moving a small value between SMs is cheap, and ordering it is not. On the H100, the fence that orders a write costs more than three times a load from another SM's shared memory and, as the release of a cluster barrier, makes up 89--90\% of the barrier. In LLM decode on the H100, the notification that a result is ready takes up to 6.0\% of a step in two megakernels, and cluster barriers take up to 9.9\% of ClusterFusion's kernel. On the B200, the fence is 2.5 to 2.6 times cheaper, but the notification takes up to 11.9\% of a step. Faster memory shortens the step, not the hand-off through L2. These shares bound what hardware support for synchronization between SMs can gain. In software, a narrow PTX fence removes at least 91\% of the release but orders only a block's own shared memory. This fence and other cheaper forms of ordering fail where a block writes into another block's shared memory or rewrites a buffer before an earlier read of it has finished. ClusterFusion contains two such rewrites: its full barriers hide one, and the other gives rare wrong results.
\end{abstract}


\section{Introduction}

The NVIDIA Hopper architecture added thread block clusters and distributed shared memory (DSM). The thread blocks of a cluster can run on different streaming multiprocessors (SMs) and read and write each other's shared memory. With kernel fusion, which combines several kernels into one, LLM inference systems now pass intermediate results from SM to SM inside the fused kernel. ClusterFusion~\cite{luo2025clusterfusion} fuses the attention part of a decoder layer into one kernel whose blocks combine partial results over DSM. Megakernels such as the one of Hazy Research~\cite{hazy2025bubbles} and MPK~\cite{cheng2026mpk} run a whole forward pass as one persistent kernel and hand results from one SM to another through global memory. The account of the Hazy megakernel attributes 42\% of a 600~$\mu$s forward pass on a B200 to storing activations, waiting for them to become visible and loading them~\cite{hazy2025bubbles}.

Every such hand-off needs an order. The consumer SM may use the data only after the producer's writes are visible to it. Between two kernels that run one after the other, the end of the first makes all of its writes visible to every SM before the second starts; inside a fused kernel, the SMs must provide this order themselves, with fences, barriers and counters. Earlier studies measured the latency and bandwidth of DSM~\cite{luo2024hopper,jin2024noc} and the time of a cluster barrier~\cite{luhnen2024cluster,li2026credit}, and a recent characterization of DSM studies cluster synchronization in a simulator that charges the barrier a fixed latency~\cite{jeong2026dsm}. Three questions remain open on hardware: what each ordering operation costs compared with moving the data, on Hopper and on Blackwell; how much of an LLM decode step synchronization between SMs takes; and when the cheaper forms of ordering that PTX offers are correct.

We answer them on an H100 and a B200 with microbenchmarks and three open-source LLM inference systems, with times in SM clock cycles unless another unit is given.\footnote{We will release the microbenchmarks, our changes to the three systems, the scripts that run them and the raw results as open source on acceptance.} Our measurements support three claims: \emph{between SMs, moving data is cheap and ordering it with a fence is expensive; the newer B200 made the fence cheaper but not the hand-off through L2, whose share of an LLM decode step grew; and the cheaper forms of ordering fail where a block writes into another block's shared memory or writes a buffer again before an earlier read of it has finished.} Each contribution supports one of them.

\begin{itemize}
\item \textbf{The cost of one synchronization step on two GPUs} (Section~\ref{sec:cost}). With microbenchmarks, we time the single operations of a synchronization step (loads, fences, cluster barriers) and whole hand-offs, in which the receiver must also learn that the data have arrived. The release of a cluster barrier executes the same memory barrier as the usual fence (\code{fence.acq\_rel.cluster}). The stores that slow this fence differ between the two GPUs and are consistent with two designs of a memory barrier in an NVIDIA patent~\cite{patent788}. For whole hand-offs of 4 to 64~B, a push into the receiver's shared memory is 1.8 to 2.1 times faster than the fastest hand-off through L2 on the H100 and 2.1 to 2.4 times faster on the B200.
\item \textbf{The share of synchronization in LLM decode} (Section~\ref{sec:llm}). In the Hazy megakernel and MPK, we count the hand-offs on the critical path of a decode step by adding a delay to every hand-off. The notification of these hand-offs, the signal that a result is ready, takes \mbox{1.3--6.0\%} of a step on the H100 and 3.9--11.9\% on the B200, whose faster memory shortens the step but not the hand-off through L2. In ClusterFusion's fused kernel, whose blocks separate their exchanges with cluster barriers, these barriers take 7.8--9.9\% of the kernel time on the H100. These shares bound what hardware support for synchronization between SMs can gain in these systems (Section~\ref{sec:implications}).
\item \textbf{Where the cheaper forms fail} (Section~\ref{sec:fail}). The narrow fence, which orders only the block's own shared memory, and the relaxed arrive, a barrier arrive without release semantics, are cheaper because they order less. We find three cases in which a buffer is written again before an earlier read of it has finished; in these tests, every form whose order PTX documents stayed correct on both GPUs. ClusterFusion contains two such cases. Its full barriers hide the first only while no block falls behind, and the second gives rare wrong results even with the full barriers. With both cases removed, cheaper barriers save 3.3--9.0\% of the kernel time with no wrong result in 3.8 million calls. In four workloads of Jeong et al.~\cite{jeong2026dsm}, the narrow fence and the relaxed arrive remove 31--68\% of the time that DSM adds and change no check result.
\end{itemize}

%
\section{Background}

\subsection{SMs, clusters and distributed shared memory}

An H100 has 132 SMs and a B200 148. Each thread block runs on one SM and owns a region of that SM's shared memory. A thread block cluster is a group of blocks that the GPU schedules together on the SMs of one GPU processing cluster (GPC)~\cite{cudaguide2110}. The SMs that share clusters with one another form an \emph{SM group}, which is a GPC or a part of one. The H100 has eight GPCs~\cite{andersch2022hopper} and twelve SM groups (Section~\ref{sec:platform}). Inside a cluster, a block can load from, store to and atomically update the shared memory of another block. Together, the shared memories of the blocks of a cluster form its distributed shared memory (DSM). A block can also write into another block's shared memory asynchronously: \code{st.async} stores a value and \code{cp.async.bulk} copies a range, and both report their completion on an \emph{mbarrier} object in the destination block's shared memory~\cite{ptxisa}.

\begin{figure*}[t]
\centering
\includegraphics[width=\textwidth]{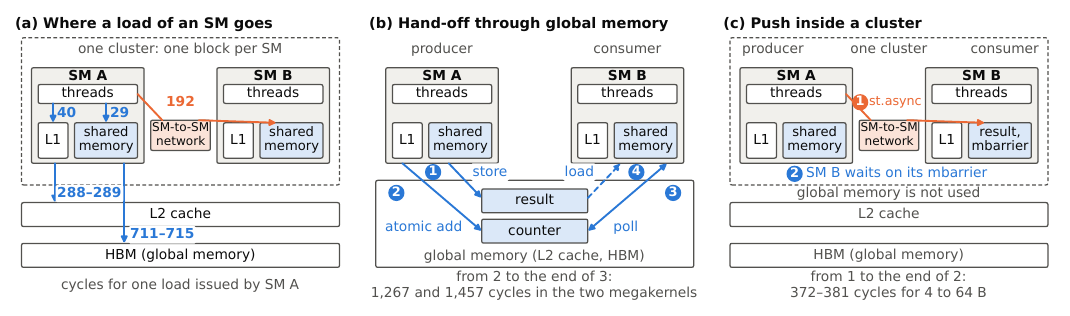}
\caption{(a) The memories that a thread of an SM can read, with the time of one load on the H100 (Section~\ref{sec:scale}). Inside a cluster, a load from another SM's shared memory goes through the network between the SMs and not through the L2 cache~\cite{jin2024noc,jeong2026dsm}. (b) A hand-off through global memory, as in the two megakernels: the producer stores its result (1) and adds to a counter (2); the consumer polls the counter (3) and then loads the result (4). The notification time runs from step 2 to the end of step 3. (c) A push inside a cluster: the producer writes the result into the consumer's shared memory with \code{st.async} (1), and the consumer waits on its own mbarrier, which counts the arriving bytes (2). All times in the figure are for the H100.}
\label{fig:overview}
\end{figure*}

\subsection{Ordering between SMs}

A write of one thread is not guaranteed to be visible to a thread on another SM until an ordering operation has executed. A \emph{fence} \code{fence.acq\_rel} with scope \code{.cta}, \code{.cluster}, \code{.gpu} or \code{.sys} orders the memory accesses of the executing thread for the threads of that scope~\cite{ptxisa}. A \emph{cluster barrier} (\code{barrier.cluster.arrive} and \code{barrier.cluster.wait}; \code{cluster.sync()} in CUDA) blocks until every thread of the cluster has arrived; its arrive has release semantics unless it carries the qualifier \code{.relaxed}, and its wait has acquire semantics. An \emph{mbarrier} counts arrivals and the bytes of asynchronous operations, and a thread can arrive on the mbarrier of another block of its cluster. PTX ISA 8.6 added the \emph{restricted fence} \path|fence.release.sync_restrict::shared::cta.cluster|, which orders only operations on the executing block's own shared memory. We call \code{fence.acq\_rel.cluster} the \emph{usual fence}, because its machine code contains the same memory barrier instruction as the release of \code{cluster.sync()} (Section~\ref{sec:barrier}), and the restricted fence the \emph{narrow fence}.

\subsection{Two kinds of hand-off}

In the megakernels, a task on one SM that needs the result of a task on another SM waits for a \emph{hand-off through global memory} (Fig.~\ref{fig:overview}(b)). The producing task stores its result in global memory and then adds to a counter in global memory; the consuming task polls the counter until it reaches the expected count and then loads the result. MPK's producer adds with \code{atom.add.release.gpu} and its consumer polls with \code{ld.acquire.sys}; for this pair of a release and an acquire, PTX guarantees that a consumer that reads the new count also reads the result stored before the add~\cite{ptxisa}. The Hazy megakernel's producer adds with CUDA's \code{atomicAdd} and its consumer polls with a \code{volatile} load, with neither a release nor an acquire on the counter, so PTX does not guarantee that the consumer reads the new result. Inside a cluster, a producer can instead \emph{push} the result into the consumer's shared memory (Fig.~\ref{fig:overview}(c)); Meld~\cite{he2026meld} uses this form. ClusterFusion combines the partial results of its four blocks with three scalar all-reduces, which update a neighbor's shared memory directly, and two vector reductions, which exchange data with \code{cp.async.bulk}, and it separates these steps with \code{cluster.sync()}.

\section{Methodology}

\subsection{Platforms}
\label{sec:platform}

\begin{table}[t]
\caption{Platforms}
\label{tab:platform}
\centering
\scriptsize
\setlength{\tabcolsep}{3pt}
\begin{tabular}{@{}>{\raggedright\arraybackslash}p{2.35cm}>{\raggedright\arraybackslash}p{2.95cm}>{\raggedright\arraybackslash}p{2.95cm}@{}}
\toprule
GPU & NVIDIA H100 SXM5 & NVIDIA B200 \\
\midrule
PCI device ID & 0x2339 & 0x2901 \\
Compute capability & 9.0 & 10.0 \\
SMs & 132 & 148 \\
GPU memory & 95{,}830 MiB & 183{,}359 MiB \\
Power limit; ECC & 700 W; enabled & 1{,}000 W; enabled \\
SM clock (driver) & 1{,}980 MHz & 1{,}965 MHz \\
HBM (driver attributes) & 6{,}016-bit bus at 1{,}593 MHz, its only clock; 2{,}396 GB/s & 7{,}680-bit bus at 3{,}996 MHz; 7{,}672 GB/s \\
HBM read rate, reads of 4~GiB & 2{,}234--2{,}242 GB/s & 6{,}936--6{,}956 GB/s \\
Compiler & \code{nvcc} of CUDA 12.8, GCC 13.2 & \code{nvcc} of CUDA 12.8.1, GCC 13.3 \\
\bottomrule
\end{tabular}
\end{table}

Table~\ref{tab:platform} lists the two platforms: an HPC system whose nodes hold four H100 GPUs each, and rented B200s; every B200 value comes from one B200, except those of five later tests, each run on another B200. The memory of these H100s peaks at 2{,}396~GB/s, 28.5\% below the 3.35 TB/s of NVIDIA's 80 GB H100 SXM~\cite{nvidiah100}; because a decode step reads the model's weights from HBM, Section~\ref{sec:limitations} gives the notification shares measured on a rented one. Merging the sets of SMs on which the blocks of each cluster ran gives twelve SM groups on the H100 (two of 18 SMs, five of 16, one of 8 and four of 2) and eleven on the B200 (three of 20, four of 18, one of 10 and three of 2). Meld reports the same groupings~\cite{he2026meld}, and Kuruppu et al. find the same twelve groups on the H100~\cite{kuruppu2026nonideal}.

Each test runs alone on one GPU. On the H100, most tests were repeated in jobs on different nodes, and a range in this paper is the minimum and the maximum over all result files of a test. On the B200, the microbenchmarks ran twice, about an hour apart, and the means of 41 fence, barrier, memory-access and hand-off values without outstanding stores differ by at most 0.5\% between the two runs. In the microbenchmarks, the SM cycle counter advanced by 1.980 or 1.995 counts per nanosecond of the global timer on the H100, depending on the run, and by 1.965 on the B200, so a cycle lasts \mbox{0.8--1.5\%} longer on the B200 than on the H100. We convert times measured in nanoseconds to cycles at 1.98 cycles per nanosecond on the H100 and 1.965 on the B200.

\subsection{Microbenchmarks}

In our microbenchmarks that measure time, thread 0 reads the cycle counter of its SM before and after the timed region. With \code{cuobjdump} we inspected the machine code of every microbenchmark for both GPUs. Each timed region holds the instructions under test. Unless stated otherwise, a microbenchmark runs on one SM, one cluster or one pair of SMs. A fence or barrier test measures the region 2{,}000 times after 20 warm-up iterations and takes the mean; a result is the median of five launches. When a fence or barrier test times only \code{fence.acquire.sync\_restrict} (one \code{NOP} in the H100 machine code), the test's first and last counter readings still differ by 2 to 6\cyc\ on the H100 and 4 to 10 on the B200, depending on the test. We do not subtract these cycles from the reported times. Load latencies come from a chain of dependent loads. A hand-off test sends a message from one SM to another and back; the receiving SM checks every word for correctness. The one-way time of a launch is half the mean of 1{,}000 round trips; a result is the median of 11 launches. In the reported hand-off tests, the push's wait loop contains only the poll, and for the hand-off through L2 we report the faster of the loops with and without a read of the global timer as a time limit. Pauses of 10 to 500~ns between two polls (\code{\_\_nanosleep}) shorten the hand-off through L2 at 4 to 64~B by at most 11.3\% on the H100 and by at most 4.1\% on another B200; the reported times, including the fastest hand-off through L2, have no pause.

\subsection{LLM inference systems}

We ran the Hazy Research megakernel with Llama-3.2-1B at contexts of 127 and 2{,}047 tokens and MPK with Llama-3.2-1B, Qwen3-1.7B and Qwen3-8B, in decode with one request and in MPK also with 2 to 16 requests. Two measurements give the notification's share of a decode step.

\textbf{Hand-offs on the critical path.} We add a fixed delay $d$ to every hand-off. The producer stores a time stamp with its signal, and the consumer waits until $d$ has passed since the time stamp. In the Hazy megakernel, storing the time stamp takes two atomic operations and a fence, which lengthen a decode step by 79--94~$\mu$s on the H100 and 147~$\mu$s on the B200. If $k$ hand-offs lie on the critical path, the delay lengthens a decode step by $k\,d$, so $k$ is the slope of the step time against $d$. We use delays of 0 to 4{,}000 ns, nine in MPK with three runs each and ten in the Hazy megakernel with ten runs of 20 decode steps each. Below a delay of 874--954~ns on the H100 and 1{,}294--1{,}354~ns on the B200, the step time does not grow with the delay, because a shorter delay ends before the consumer sees the signal; we fit the slope above these delays.

\textbf{Notification time.} In one decode step, the producer reads the GPU's global timer at its signal, and the consumer when its wait ends; we keep the waits that started before the signal. The timer counts nanoseconds in steps of 32~ns on both GPUs. In MPK, none of the 27{,}796 recorded intervals on the H100 and 32{,}111 on the B200 is negative, and on the H100 the medians of the 128 waiting SMs, each over the three models, lie between 704 and 736 ns, so the readings of different SMs agree to within 32 ns, one step of the timer. The notification's share is $k$ times the median notification time, divided by the step time of the unchanged Hazy megakernel or of MPK's build with the time stamps and $d=0$; two of MPK's $k$ hand-offs pass through its scheduler and are counted with the median time of all hand-offs through the scheduler.

\textbf{ClusterFusion.} We ran its fused kernel in its Llama-2-7B configuration (hidden size 4{,}096, 32 heads, clusters of four blocks) with random weights at contexts of 1{,}024 and 4{,}096 tokens; one launch takes 123.0--124.7 and 146.0--148.0~$\mu$s. We classified the kernel's \code{cluster.sync()} barriers by whether they order a write into another block's shared memory; in a build with timers, thread 0 of each block reads the cycle counter of its SM before and after every barrier. Every call of a modified build (Section~\ref{sec:cf-variants}) is compared with the original kernel, the keys and values bit for bit and the output against four times the spread of the original's outputs, which vary slightly because the kernel adds the heads with atomic operations in a varying order. In all but the first four jobs, the calls alternate between two inputs, so that a read of the previous call's data gives a wrong result.

\section{The Cost of One Synchronization Step}
\label{sec:cost}

\subsection{Moving against ordering}
\label{sec:scale}

\begin{figure}[t]
\centering
\includegraphics[width=\columnwidth]{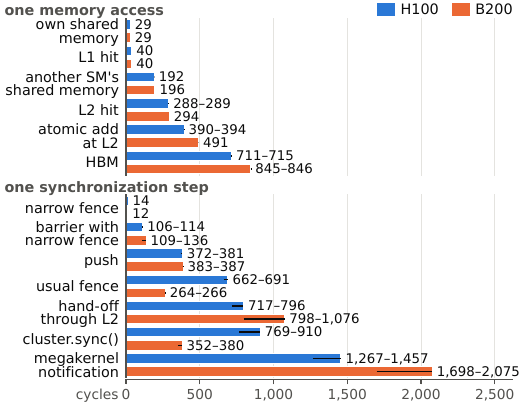}
\caption{One memory access and one synchronization step on the H100 and the B200, each with nothing else running on the GPU, except the megakernel notification, a median inside the running systems. The memory accesses are loads, except the atomic add. The fences have nothing to wait for. The push and the hand-off through L2 carry 4 to 64~B, with one warp of the receiver waiting. The B200's barrier with the narrow fence was timed on another B200. A black line marks the range over all result files.}
\label{fig:scale}
\end{figure}

Fig.~\ref{fig:scale} places memory accesses and synchronization steps on one scale. On the H100, a load from the other SM's shared memory in a cluster of two blocks takes 192\cyc, less than a load that hits in L2 (288--289\cyc), in agreement with the 191\cyc\ that CREDIT reports~\cite{li2026credit} and close to the averages of 196 to about 213\cyc\ that Jin et al.\ report for SMs at different distances in a GPC~\cite{jin2024noc}; the load latencies agree within 1\% on eight GPUs in two nodes. With one block of 256 threads per SM, the load stays faster than an L2 hit while other threads read from other SMs' shared memory, unless several SMs read from the same SM at the same time. In a second test on the H100, a chain of loads from another SM's shared memory takes on average 205--217\cyc\ with one partner, 237--238\cyc\ while each of 16 blocks reads 8~KB from each of the others, and up to 3{,}683\cyc\ in the slowest block while 15 blocks read 8~KB from block 0 of the cluster, whose SM serves all of these requests; the B200's chain takes \mbox{205--226}, \mbox{244--245} and up to 2{,}348\cyc\ in these cases. With the GPU filled with clusters, these times are within 3\% of those with one cluster on the H100 and up to 31\% longer on the B200. The 31\% comes from the B200's SM groups. On another B200, a single cluster always ran in the SM group that serves such reads fastest, and the same reads took 29--40\% longer in the six other groups that hold clusters of 16; on the H100, the seven such groups agree within 0.5\%.

On the H100, the usual fence takes 662--691\cyc\ when the SM has written nothing, 3.45 to 3.60 times a load from another SM's shared memory (192\cyc) and about as long as a load from HBM (711--715\cyc); a cluster barrier takes 769--910\cyc, more than the fence. A push of 4 to 64~B into another SM takes 372--381\cyc, less than the fence and about half of a hand-off through L2 (717--796\cyc).

On the B200, the loads take 196\cyc\ from another SM's shared memory, 294 from L2 and 845--846 from HBM, as long as on the H100 or longer. An atomic add at L2 takes 491\cyc\ against 390--394 on the H100, 1.26--1.27 times as long in nanoseconds. For the B200, the compiler emits the test's add of zero as an atomic OR; on another B200, the OR and an atomic add each took 501\cyc. The usual fence takes 264--266\cyc, 2.5 to 2.6 times less than on the H100 and 1.35 to 1.36 times a load from another SM's shared memory, and \code{cluster.sync()} takes 352--380\cyc. The push takes 383--387\cyc, more than the fence, and remains 2.08--2.44 times faster than the fastest hand-off through L2 at 4 to 64~B.

%
\subsection{Inside the cluster barrier}
\label{sec:barrier}

The call \code{cluster.sync()} executes a release and then the arrive and the wait. Timing the same barrier with a relaxed arrive separates the two. In clusters of 2, 4, 8 and 16 blocks, the arrive and the wait take 82--91\cyc\ on the H100 and \mbox{84--112}\cyc\ on the B200, and the release, taken as the difference, is 89--90\% of the barrier on the H100 and 71--76\% on the B200. In the machine code, the release of \code{cluster.sync()} and the usual fence contain the instruction of the fence of scope \code{.gpu}, \code{MEMBAR.ALL.GPU}, for Hopper and for Blackwell targets (\code{sm\_100}, \code{sm\_103}, \code{sm\_120}); the B200 executes the same machine code of the usual fence 2.5 to 2.6 times faster. Narrowing the scope from \code{.gpu} to \code{.cluster} therefore does not make the fence cheaper, and \code{fence.acq\_rel} takes 662--691\cyc\ at both scopes on the H100 and \mbox{264--266}\cyc\ on the B200, against 13 and 11\cyc\ at \code{.cta} (7 more than \code{fence.acquire.sync\_restrict} on both GPUs), which orders only for the block's own threads.

\subsection{What the usual fence waits for}
\label{sec:fenceload}

\begin{table}[t]
\caption{The usual fence when stores are outstanding, in cycles. One cluster unless the whole GPU is named; a block's own stores are issued by every thread just before its fence, and with the whole GPU busy they go to global memory or into another block's shared memory}
\label{tab:fence}
\centering
\scriptsize
\setlength{\tabcolsep}{3pt}
\begin{tabular}{@{}>{\raggedright\arraybackslash}p{5.6cm}rr@{}}
\toprule
Condition & H100 & B200 \\
\midrule
Nothing outstanding & 662--691 & 264--266 \\
1 store per thread to global memory & 667--695 & 582--600 \\
16 stores per thread to global memory & 687--757 & 795--808 \\
Only other SMs keep stores to global memory in flight & 759--1{,}733 & 270--274 \\
Whole GPU busy, 16 stores per thread & 2{,}410--2{,}859 & 1{,}664--2{,}097 \\
\midrule
Narrow fence, nothing outstanding & 14 & 12 \\
Narrow fence, whole GPU busy, 16 stores per thread & 312--390 & 236--316 \\
\bottomrule
\end{tabular}
\end{table}

With stores outstanding, the two GPUs respond in opposite ways (Table~\ref{tab:fence}). On the H100, the SM's own stores to global memory add little, and the stores that only other SMs keep in flight raise the fence to \mbox{759--1{,}733}\cyc, against \mbox{678--688}\cyc\ in the same test without these stores. On the B200, the SM's own stores raise the fence to \mbox{582--600}\cyc\ with one store per thread and \mbox{795--808}\cyc\ with 16, and other SMs' stores raise it only to \mbox{270--274}\cyc, against \mbox{267--268}\cyc\ in the same test without them.

These behaviors match two implementations of a memory barrier that an NVIDIA patent on DSM describes~\cite{patent788}. In the first, which the patent gives as the earlier one, the SM sends a message to every memory destination and waits for an acknowledgement from each. Such a barrier costs a round trip through the memory system even when the SM has written nothing, and other SMs' traffic delays the acknowledgements, as on the H100. In the second, which the patent describes for requests to DSM, the SMs count their outstanding requests and the barrier waits until the counts reach zero. Such a barrier costs less than the first when nothing is outstanding and grows with the requests that it counts. The B200's fence grows with the SM's own stores to global memory and hardly with other SMs', which suggests that the B200 counts stores to global memory in this way.

%
\subsection{The narrow fence}
\label{sec:narrow}

CUTLASS~\cite{cutlass} and QuACK~\cite{quacknote} place the narrow fence before an mbarrier arrive, and three other code bases~\cite{modular2026,flashinfer2026,sglang2026} place it before a relaxed cluster barrier; we measure its cost and its limits. The compiler translates the narrow fence into \code{MEMBAR.ALL.CTA} and \code{FENCE.VIEW.ASYNC.S}, which take 14\cyc\ on the H100 and 12 on the B200, 8 more than \code{fence.acquire.sync\_restrict} on both GPUs. A cluster barrier with the narrow fence as its release takes 106--114\cyc\ on the H100 and 109--136 on another B200, 24 more than with a relaxed arrive, so the narrow fence removes 96--97\% of the release on the H100 and 91\% on that B200, 663--796 and 244--249\cyc\ per barrier. With the whole GPU busy and 16 stores per thread, the narrow fence takes less than a fifth of the usual fence (Table~\ref{tab:fence}).

The narrow fence orders only the block's own shared memory. In a visibility test, one block writes a message of 256 or 4{,}096 words into another block's shared memory, both pass a barrier, and the other block reads the message; on each of four H100s, the test performed 67.6 billion reads per barrier form. With the narrow fence in place of the release, the other block read a stale value in up to 0.0055 per million reads, against 0.33--0.75 per million with a relaxed arrive and none with \code{cluster.sync()}. On the B200, at 256 words, the rates were 608--639 per million with a relaxed arrive, up to 0.00053 with the narrow fence and 0 with \code{cluster.sync()}. A barrier after writes into another block's shared memory therefore needs the usual release (Section~\ref{sec:fail}).

Where the narrow fence is correct, the form of the barrier can decide which algorithm is faster. We implemented the collectives that Jeong et al.~\cite{jeong2026dsm} simulate, with the data read by the receiver, so that every block writes only its own shared memory. In one cluster of 16 blocks on the H100, a tree reduction takes 6{,}887--6{,}901\cyc\ at 256~B per block with \code{cluster.sync()} before each of its four rounds and 2{,}875 with the narrow fence, about 1{,}000 less per round. At 8~KB, the tree is slower than a flat reduction with \code{cluster.sync()} (8{,}609--8{,}620 against 6{,}802--6{,}834\cyc) and faster with the narrow fence (4{,}558--4{,}562 against 5{,}550--5{,}558\cyc). No form of the barrier gave a wrong result in these collectives.

Our 32-bit integer all-reduce uses no cluster barrier. The other blocks add their vectors into the root block with \code{red.async}, the root returns the sum with \code{st.async}, and each receiving block's mbarrier counts the arriving bytes; only the root executes a fence. In one cluster of 2 to 16 blocks with 4 to 64~B per block, this all-reduce takes 54--61\% less time on the H100 and 29--35\% less on the B200, whose cluster barrier is cheaper, than an all-reduce with the same reduction and three calls of \code{cluster.sync()}; neither gave a wrong result. With 4~KB per block in clusters of 8 and 16 blocks, where the root alone sends 28 and 60~KB, the all-reduce with \code{cluster.sync()} is faster. The reduction into the root needs integer data, because PTX's asynchronous reductions into another block's shared memory accept only integer types~\cite{ptxisa}.

\subsection{A hand-off between two SMs}
\label{sec:handoff}

A hand-off moves a message from one SM to another, and the receiver must know when the whole message has arrived. Through L2, we time two protocols: in one, the sender stores the data and then sets a separate flag with a release store; in the other, as in the low-latency protocol of NCCL~\cite{nccl}, every 8-byte word carries 4 bytes of data and the message's sequence number, so that one load returns the data and the indication of its arrival. In a push, the sender writes into the receiver's shared memory with \code{st.async}, and the receiver's mbarrier counts the bytes. For each protocol, we report its fastest variant in which one warp of the receiving block waits, except in the hand-offs through L2 of 1 and 4~KB, where every thread polls the words that it reads. The push runs between the two SMs of a cluster of two blocks. Against the push, the hand-off through L2 uses the fastest pair of SMs timed below at 4~B, otherwise the faster of two pairs, one inside an SM group and one across groups, or only the latter where we move the buffers.

With the message buffers at their first position, the push is 1.80--2.12 times faster than the fastest hand-off through L2 at 4 to 64~B on the H100 and 2.08--2.44 times on the B200. At 256~B to 4~KB, it is 1.71--1.96 (H100) and 2.13--2.31 (B200) times faster, and at 16~KB 1.54 and 1.59 times. At 4~B to 4~KB and over 12 positions of the buffers, moved by 0 to 32~KB, it is 1.70--2.26 times faster on the H100 and 1.93--4.00 on the B200.

The hand-off through L2 is slower on the B200. To time this hand-off across the whole GPU, we divide the SMs into sets. An SM group of 16, 8 or 2 SMs is one set, and a group of 18, 20 or 10 SMs forms two sets, the SMs of its largest cluster and the rest, which gives 14 sets on the H100 and 19 on the B200. We time a hand-off of 4~B between the first SMs of every pair of sets, 91 pairs on the H100 and 171 on the B200, and between the first two SMs of each set, with the message buffers at 12 positions, moved by 0 to 32~KB. Two runs on one GPU differ by at most 4.5\% for any pair and position. On average, a hand-off takes 562~ns on the B200 against 432~ns on the H100, 1.30 times as long. The B200 consists of two dies joined by a chip-to-chip interconnect~\cite{nvidiablackwell}, but the longer hand-off is not limited to SMs far apart. Between the first two SMs of one set, which share a GPC, a hand-off takes 525 against 377~ns, 1.39 times as long. A chain of dependent loads that hit in L2 takes 149 against 145--146~ns per load, only 1.03 times as long, with the plain load and with the strong load (\code{ld.relaxed.gpu}) with which the hand-off polls, whereas an atomic add at L2 takes 1.26--1.27 times as long (Section~\ref{sec:scale}).

On both GPUs, the time also depends on where the buffers lie. We call a pair slow at a position when its hand-off takes 925\cyc\ or more on the H100 or 1{,}300\cyc\ or more on the B200. Of the pairs in different sets, 45 of 91 on the H100 and 88 of 171 on the B200 are slow at some positions, where they take 78--216 and 221--457\cyc\ longer than at their other positions. No pair is slow at every position, and no pair within one set is slow at any. Without the slow positions, a hand-off between SMs of different sets still takes 529~ns on the B200 against 399~ns on the H100, 1.33 times as long.

%
\section{Synchronization in LLM Inference}
\label{sec:llm}

\subsection{Hand-offs in megakernels}
\label{sec:megakernels}

\begin{table}[t]
\caption{Hand-offs on the critical path of one decode step: count $k$, median notification, step time, and the share of the notification. On the H100, $k$ over delays of 1{,}000--1{,}500 and 1{,}500--4{,}000~ns; on the B200, over 1{,}500--4{,}000~ns}
\label{tab:megakernels}
\centering
\scriptsize
\setlength{\tabcolsep}{4pt}
\begin{tabular}{@{}lrrrr@{}}
\toprule
System, model & $k$ & Notif. & Step & Share \\
 & & (cycles) & ($\mu$s) & (\%) \\
\midrule
\multicolumn{5}{@{}l}{\emph{H100}} \\
Hazy, Llama-3.2-1B, 127 tokens & 43.4--50.8 & 1{,}267 & 1{,}248 & 2.2--2.6 \\
Hazy, Llama-3.2-1B, 2{,}047 tokens & 42.9--50.6 & 1{,}267 & 2{,}094 & 1.3--1.5 \\
MPK, Llama-3.2-1B & 130.8--132.6 & 1{,}457 & 1{,}842 & 5.5--5.6 \\
MPK, Qwen3-1.7B & 189.4--223.2 & 1{,}457 & 2{,}843 & 5.1--6.0 \\
MPK, Qwen3-8B & 240.1--287.5 & 1{,}457 & 8{,}606 & 2.1--2.5 \\
\midrule
\multicolumn{5}{@{}l}{\emph{B200}} \\
Hazy, Llama-3.2-1B, 127 tokens & 72.4 & 1{,}698 & 618 & 10.1 \\
Hazy, Llama-3.2-1B, 2{,}047 tokens & 72.3 & 1{,}698 & 1{,}605 & 3.9 \\
MPK, Llama-3.2-1B & 130.2 & 1{,}949 & 1{,}454 & 9.3 \\
MPK, Qwen3-1.7B & 217.9 & 2{,}075 & 1{,}983 & 11.9 \\
MPK, Qwen3-8B & 274.3 & 2{,}012 & 4{,}560 & 6.3 \\
\bottomrule
\end{tabular}
\end{table}

\begin{figure}[t]
\centering
\includegraphics[width=\columnwidth]{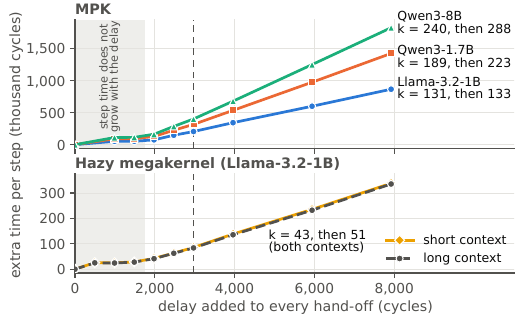}
\caption{Latency injection on the H100. The decode step grows with the delay added to every hand-off; the slope $k$ is the number of hand-offs on the critical path. With any delay, every consumer loads the producer's time stamp and reads the timer at least once, which lengthens the step by a fixed amount, 24--111 thousand cycles. In the shaded range, which ends at 1{,}750 cycles, the step time does not grow with the delay; the dashed line marks 2{,}970 cycles, above which the slope of four of the five lines is 17--20\% larger.}
\label{fig:injection}
\end{figure}

Table~\ref{tab:megakernels} gives the counts $k$, times and shares, and Fig.~\ref{fig:injection} shows the latency injection from which the H100's counts come. In four of the five configurations, the slope $k$ is 17--20\% larger above a delay of 2{,}970\cyc\ (1{,}500~ns) than below. A delay lengthens each chain of hand-offs in proportion to its number of hand-offs, so at a larger delay a chain with more hand-offs can become the longest. We report the shares for both ranges. Two earlier runs repeat MPK's slopes over 1{,}980--3{,}960\cyc\ within 3\%.

On the H100, the notification takes 1.3--6.0\% of a decode step over both megakernels and all models. In MPK, the median notification takes about 6{,}700--8{,}100\cyc\ for the two hand-offs through its scheduler and 1{,}457\cyc\ for the others. MPK's share is smallest for the largest model, whose step grows with the size of its layers. These shares count the notification only. A third time stamp in MPK, taken when the consumer's first load of its input has returned, shows that this load takes 291--300\cyc\ for Llama-3.2-1B and \mbox{Qwen3-1.7B}, about one load from L2; with it, their share is at most 7.3\%.

From 1 to 16 requests, MPK's shares on the H100 stay within 4.5--5.9\% for the two small models and 2.0--2.5\% for Qwen3-8B. The step grows by a factor of 1.06--1.11, so the time per generated token falls by a factor of 14.4--15.1.

\subsection{Why the shares are larger on the B200}

On the B200, the notification takes 3.9--11.9\% of a decode step (Table~\ref{tab:megakernels}), 1.7 to 3.9 times its share on the H100 with the same delays; with the consumer's first load, MPK's shares rise to 11.4\%, 13.3\% and 7.5\%. With the same delays, $k$ on the B200 is 0.95 to 0.98 times the H100's in MPK and 1.43 times in the Hazy megakernel. Two further changes are common to both megakernels. First, the decode steps are 1.27 to 2.02 times shorter. The B200 reads 3.1 times as many bytes per second as our H100 (Table~\ref{tab:platform}), so reading the weights once at these rates takes 53--89\% of a step on the H100 and 22--58\% on the B200. Second, the notification is 1.35 to 1.43 times as long in nanoseconds, 992--1{,}056~ns in MPK and 864~ns in the Hazy megakernel. A notification includes an atomic at L2 and the consumer's polling through L2. On the B200, an atomic at L2 takes 1.26--1.27 times as long, and a small hand-off through L2 takes 1.30 times as long on average (Sections~\ref{sec:scale} and~\ref{sec:handoff}).

In the Hazy megakernel at 127 tokens, a pass takes 618~$\mu$s on the B200. Its authors attribute 42\% of their 600~$\mu$s pass to storing, waiting and loading~\cite{hazy2025bubbles}; we measure the waiting, the notification of the critical hand-offs, at 10.1\%. In one sweep, MPK's shares on the B200 fall from 9.3\%, 11.2\% and 6.1\% with one request to 7.3\%, 9.5\% and 4.4\% with 16 requests, which need MPK's limit of 16 instead of 8 tokens per step.

\subsection{Cluster barriers in ClusterFusion}
\label{sec:cfbarriers}

ClusterFusion's fused kernel executes 23 cluster barriers per launch: 17 order only accesses to the block's own shared memory, and 6 order a write into another block's shared memory. In four runs with timers around every barrier, the 23 barriers take 22{,}650--24{,}150\cyc\ per launch, 985--1{,}050\cyc\ each on average, or 7.8--9.9\% of a launch of the original kernel and 8.3--10.8\% of a block's time in the kernel with timers. Six of the 17 belong to the kernel's two vector reductions. They take 6{,}816--6{,}912\cyc\ per launch, about three times as long as the four exchanges between SMs and the four local adds of these reductions, 2{,}342--2{,}355\cyc\ (one run of 270 launches).

%
\section{Where the Cheaper Forms Fail}
\label{sec:fail}

\subsection{Three windows}
\label{sec:reuse}

\begin{table}[t]
\caption{Received messages that hold words of the next message on the H100, over two jobs. M: million messages per job for each form, size and delay; ppm: per million messages}
\label{tab:reuse}
\centering
\scriptsize
\setlength{\tabcolsep}{2.5pt}
\begin{tabular}{@{}p{5.6cm}r@{}}
\toprule
Order between the read and the overwrite & Wrong \\
\midrule
\multicolumn{2}{@{}l}{\emph{Pull: block 1 loads 8~KB from block 0 (13.2~M)}} \\
none; overwrite after 0, 200, 1{,}600\cyc & $>$99.999\%, 0.13--0.18\%, 0 \\
relaxed cluster barrier & 5.4--5.7\% \\
narrow fence, relaxed cluster barrier & 2.1--2.3\% \\
relaxed mbarrier arrive & 161--223~ppm \\
release: cluster barrier or mbarrier arrive & 0 \\
\midrule
\multicolumn{2}{@{}l}{\emph{Source of a bulk copy, overwritten after the copy instruction (5.28~M)}} \\
16~KB; overwrite 0, 800, 1{,}600\cyc\ later & $>$99.999\%, 120--149~ppm, 0 \\
256~B, 1~KB, 4~KB; overwrite 0\cyc\ later & 0, 0, 469--489~ppm \\
16~KB; narrow fence, relaxed cluster barrier & 99.0--99.1\% \\
16~KB; \code{cluster.sync()} & 0 \\
all sizes; acknowledgement by the receiver & 0 \\
\midrule
\multicolumn{2}{@{}l}{\emph{Slot written by the next bulk copy, 8~KB (13.2~M)}} \\
reads 400, 800, 1{,}600\cyc\ after free report & 1.1--1.6~ppm, 16.9\%, 99.999\% \\
free report after the reads & 0 \\
\bottomrule
\end{tabular}
\end{table}

The narrow fence and the relaxed arrive are cheaper because they order less. A buffer can then be overwritten before it is read; three tests each show such a window (Table~\ref{tab:reuse}). Each test runs as many clusters of two blocks as the GPU has SMs. Every word carries the number of its message, and the receiver checks every word, so a word of the next message shows such an overwrite. All delays are inserted on purpose; the rates show how long a window lasts, not how often a kernel fails.

\textbf{Pull.} Block 1 loads 8~KB from block 0's shared memory and arrives at a barrier; block 0 then overwrites the buffer. With a relaxed arrive, up to 5.7\% of the messages on the H100 and 1.9\% on the B200 held words of the next message. PTX does not order the loads before a relaxed arrive, and a narrow fence before the arrive orders only block 1's shared memory. With a release arrive, no message was wrong on either GPU.

\textbf{Source of a bulk copy.} The instruction \code{cp.async.bulk} reads its source after it has been issued, and only the receiver's mbarrier reports the copy's end. On both GPUs, an overwrite of the source right after the instruction, or after a barrier with the narrow fence, corrupted over 96\% of the messages of 16~KB and none of 256~B or 1~KB. After \code{cluster.sync()} or the receiver's acknowledgement, no message was wrong on either GPU; PTX documents an order only for the latter.

\textbf{Slot reuse.} A producer's bulk copy writes one message into a slot in the consumer's shared memory, and the next when the consumer reports the slot as free. On both GPUs, with the report 1{,}600\cyc\ before the reads, 99.999\% of the messages held words of the next message; with the report after the reads, none did. The slot is then reusable, as Meld requires~\cite{he2026meld}.

\textbf{Writes into another block's shared memory.} In collectives as in Section~\ref{sec:narrow}, but with the data written by the sender into the receiver's shared memory, the narrow fence gave wrong results on both GPUs. In a flat reduction it did so about as often as a relaxed arrive alone, in 25.0--25.1\% of the results against 25.5--25.8\% on the H100 and in 17.8\% against 17.9--18.1\% on the B200. Every wrong result came with messages of 1~KB or more. With \code{cluster.sync()} or with \code{st.async} and the receiver's mbarrier, no result was wrong in 12.2 million results on the H100 and 13.0 million on the B200.

\subsection{Published kernels}
\label{sec:cf-variants}

Of ClusterFusion's 23 cluster barriers, 17 are eligible for the narrow fence. They order only accesses to the block's own shared memory. We built three variants: the 17 barriers with the narrow fence; the 17 barriers built from mbarriers in the form that PTX documents; and the three scalar all-reduces replaced by pushes with \code{st.async}, with the same order of additions, and the other eligible barriers built from mbarriers. In three jobs, each variant saved 3.9--9.2\% of the kernel time and exposed a missing order in the kernel. In one of the jobs, the three variants gave a wrong output in 7, in 663 and in 2{,}521 of 12{,}000 calls each. With the narrow fence, the failures lay at the attention-output vector reduction. At the 14 barriers outside it, the fence saved 3.9--5.2\% with no wrong result in 36{,}000 calls, and at the three barriers of that reduction alone it gave wrong outputs in 3.9--6.3\% of the calls.

\textbf{Cause.} In each of two passes of a vector reduction, thread~0 of a block arms the block's mbarrier for an incoming bulk copy and then issues an outgoing copy from a buffer of the block's shared memory into another block. The block's threads wait for the incoming copy and add the received vector into that buffer. The wait can end before the outgoing copy is issued, and this copy reports its end only to the receiving block, so nothing orders the add after the copy has read the buffer. Once the copy is issued, this is the window of the bulk-copy test. The original barriers hide it while no block falls behind. We delayed thread 0 of one block of each cluster in the original kernel. A delay of 101 to 842\cyc\ before arming at the attention-output reduction made the output wrong in 7.4--7.6\% of the calls, against none without a delay. A delay of 335\cyc\ or more between arming and issuing at the reduction of the query, key and value made the key wrong in every call.

\textbf{Second buffer.} We gave both reductions a second buffer. The add of the first pass writes into it and the second pass copies from it, so that no pass writes a buffer that a copy of the same pass reads, and the additions and their order do not change. With this buffer, the delayed builds gave no wrong result in 48{,}000 calls, and the three variants saved 4.4--5.9\%, 3.5--4.4\% and 7.7--9.1\% of the kernel time with no wrong result in 84{,}000, 84{,}000 and 72{,}000 calls. The second buffer alone lengthened the original kernel by 0.3--0.7\%.

\textbf{A second race.} With the second buffer, a wrong key or value remained in 2 of 432{,}000 calls with two alternating inputs and in 5 of 29{,}600{,}000 calls in two longer runs of the same test, each on the four GPUs of one node. All 5 came in one run, and the values kept from them indicate a second race in the kernel's weight pipeline. In each iteration of the query, key and value projections, thread 0 issues the bulk load of the next weight tile into the half of a double buffer that the warps read in the previous iteration. Each warp arrives on that half's mbarrier after its reads, but only the reads of the new tile wait for these arrivals, not the load. A warp that falls behind warp~0 by about one load reads a later tile's weights and computes its 32 rows of the projection wrong. In all 5 calls, the wrong values lay in the rows of warps 1 to 3, never of warp 0.

\textbf{Trigger and fix.} With the node's other three GPUs idle, no call of 5{,}159{,}870 had a wrong key or value. With each of them starting and ending a short CUDA process every 5.5~s on average, 84 of 4{,}359{,}888 calls had one, including 20 of 1{,}119{,}888 calls of the original kernel. Delaying warp 3 by 8{,}000\cyc\ in one iteration of the key projection made the key wrong in all 1{,}296{,}000 calls. Each of the 2{,}160 kept calls was wrong only in warp~3's 32 rows, in every head. The same delay of warp~0 gave no wrong call. A block barrier (\code{block.sync()}) at the start of each iteration of the three projection loops and of the attention loop, which has the same form, removes the race. With it, no key or value was wrong, with or without the delay, and the median kernel time changed by less than 0.6\%. With both fixes, the three variants gave no wrong result in 3{,}840{,}000 calls and saved 4.5--5.7\%, 3.3--4.5\% and 7.3--9.0\% of the kernel time. While the node's other GPUs started and ended processes, none of 7{,}240{,}000 calls with both fixes and none of 1{,}880{,}000 with the block barrier alone had a wrong key or value, against 41 of 1{,}899{,}810 calls of the original kernel.

\textbf{Other programs.} We ran the seven workloads of the hardware comparison of Jeong et al.~\cite{jeong2026dsm} from their artifact~\cite{jeong2026artifact} on our H100. In the DSM version of SGEMM, a block writes the next tile into its buffer while other blocks may still read the current one, and its outputs differed by 0.01--0.78\% from those of the baseline without DSM in 0.57\% and 1.21\% of the elements with clusters of 4 and 8 blocks (one run each); with the barrier that it lacks, none differed. In four of the seven workloads (the stencil, 3D convolution, FDTD-2D and Split-K GEMM), the narrow fence after writes into a block's own shared memory and a relaxed cluster barrier after loads whose values the block has already used removed 31--68\% of the time that DSM adds, and no check result changed.

%
\section{Implications}
\label{sec:implications}

\textbf{The shares bound the gain of hardware support.} A mechanism that removed the notification of every hand-off would shorten a decode step of the two megakernels by at most 6.0\% on our H100 (7.3\% in MPK with the consumer's first load; 6.8\% on a rented H100 with 3.35 TB/s, Section~\ref{sec:limitations}) and by at most 11.9\% on the B200 (13.3\% in MPK with the load). A mechanism that removed every cluster barrier would shorten ClusterFusion's kernel on the H100 by at most 9.9\%, a bound that also counts the time in which a block waits at a barrier for the other blocks to arrive. These bounds assume that the hardware removes the whole cost.

\textbf{The bound grows with the memory rate.} On the B200 the fence with nothing to wait for became 2.5 to 2.6 times cheaper, but the hand-off through L2 became slower and the decode step shorter, and the share of the notification became 1.7 to 3.9 times as large. A later GPU that reads the weights faster again, without a faster hand-off between SMs, would raise the share further. The push, 1.8~to~2.1 (H100) and 2.1~to~2.4 (B200) times faster than the fastest hand-off through L2 at 4 to 64~B, is the on-chip path that a megakernel could use inside a cluster.

\textbf{Part of the cost is avoidable in software.} Where a block has written only its own shared memory, the narrow fence removes 96--97\% of the release on the H100 and 91\% on another B200. In ClusterFusion, with a second buffer in the two vector reductions and the block barrier of Section~\ref{sec:cf-variants} in the weight pipeline, all 17 eligible barriers used it with no wrong result, for 4.5--5.7\% less kernel time. Without cluster barriers, a small integer all-reduce takes 54--61\% less time on the H100 and 29--35\% less on the B200 (Section~\ref{sec:narrow}).

\textbf{A cheaper form needs a test that varies the timing.} Two failures of Section~\ref{sec:reuse} appeared only with large messages, of 4~KB or more at the source of a bulk copy and of 1~KB or more in the collectives. ClusterFusion's reductions gave wrong results, with the original barriers, only when one block was delayed on purpose. The race in its weight pipeline gave no wrong key or value in 5.2 million calls with the node's other GPUs idle and 84 in 4.4 million while they started and ended processes. A test has to vary the message sizes, delay blocks and warps on purpose, and run while processes start and end on the node's other GPUs.

\section{Related Work}
\label{sec:related}

\textbf{Measurements of DSM and of the cluster barrier.} Luo et al.~\cite{luo2024hopper} measure the latency and bandwidth of DSM on Hopper, and Jin et al.~\cite{jin2024noc} the latency between SMs of an H100. L\"uhnen et al.~\cite{luhnen2024cluster} time the arrive and the wait of a cluster barrier separately, and CREDIT~\cite{li2026credit} reports 851\cyc\ for a cluster synchronization on an H100 and 404 on an RTX~5090. Jeong et al.~\cite{jeong2026dsm} characterize when DSM helps collective workloads, name cluster synchronization as one of its overheads and study it in ClusterSim~\cite{luhnen2025clustersim}, which charges a cluster barrier fixed latencies of 610 and 60 cycles in its H100 configuration, whatever the barrier's ordering and the writes in flight~\cite{jeong2026artifact}. Other studies measure Hopper's tensor memory accelerator~\cite{bose2026tma} and the B200's tensor cores, tensor memory and decompression engine~\cite{jarmusch2025blackwell}. Xiao and Feng~\cite{xiao2010interblock} and Zhang et al.~\cite{zhang2020sync} timed barriers between the blocks of a grid on earlier NVIDIA GPUs. None of these works compares the release of the barrier, the fences and a hand-off between a Hopper and a Blackwell GPU, or measures the share of synchronization in an inference system. Our methodology follows earlier microbenchmark studies of GPUs~\cite{wong2010demystifying}.

\textbf{The fence in the cluster barrier.} An NVIDIA patent states that, at cluster scope, usage restrictions make a flush with \code{MEMBAR.CTA} in the issuing block sufficient~\cite{patent683}. A design note of QuACK~\cite{quacknote} documents the two instructions of the narrow fence (Section~\ref{sec:narrow}) and \code{MEMBAR.ALL.GPU} for an mbarrier arrive with release semantics at cluster scope. Notes of ForgeKernel~\cite{forgekernel2026} report, on Blackwell, 41\cyc\ for a relaxed cluster arrive against 854--856 for a release arrive after eight stores to global memory per thread.

\textbf{Megakernels.} In concurrent work, Qiang et al.~\cite{qiang2026megakernels} rebuild two megakernels as separate kernels on an H100, one of them the Hazy megakernel, and add the release and acquire ordering that the completion signals of both lack. ForgeMegakernel~\cite{li2026forgemegakernel} replaces grid-wide barriers with dependency counters and reports, on an H100, the time in which an SM waits for another SM; this wait includes the producer's compute time, which our notification time excludes. Fleet~\cite{chowdhary2026fleet} schedules the tasks of a persistent kernel per die of a multi-die AMD GPU and narrows the scope of its synchronization, because an atomic of device scope must be visible across all dies. NVIDIA documents a hardware-assisted hand-off between kernels or the blocks of a persistent kernel for compute capability 10.7, in which a bulk copy checks the data for a sentinel and reports on the consumer's mbarrier~\cite{cudaguide46}; our GPUs have compute capabilities 9.0 and 10.0.

\textbf{Cooperation between SMs.} Meld~\cite{he2026meld} fuses the phases of kernels with dynamic inputs into one kernel and passes intermediate results inside a cluster with an asynchronous copy into the consumer's shared memory. It reports neither times of the ordering operations nor tests of its rules for reusing a buffer, which we do. QuACK~\cite{guo2025quack} and FlashFuser~\cite{huang2026flashfuser} synchronize DSM primitives with mbarriers. Races between ordinary reads of shared memory and later bulk copies into it have been reported in persistent kernels, where compute-sanitizer did not detect them~\cite{pytorch2026race}. Litmus tests and stress tests expose weak memory behavior of GPUs~\cite{alglave2015gpu,sorensen2016exposing}, and Lustig et al.~\cite{lustig2019formal} formalize the PTX memory consistency model.

\section{Limitations}
\label{sec:limitations}

Most measurements come from H100 GPUs of one system, whose memory peaks 28.5\% below NVIDIA's 80 GB H100 SXM (Section~\ref{sec:platform}). On a rented 80 GB H100 SXM, the same method gives notification shares of \mbox{1.6--6.8\%} instead of 1.3--6.0\%. The B200 results come from one rented GPU on one day, except in five later tests, and exclude ClusterFusion, which has no build for the B200; a second B200 gives shares of \mbox{3.7--11.9\%}. The shares are for decode with models of 1~to~8 billion parameters, with one request and, in MPK, up to 16 requests that share one prompt. Batched workloads with large intermediate results, for which Meld reports gains from the on-chip links~\cite{he2026meld}, are outside this scope. The median notification comes from one recorded decode step per configuration, and each recorded interval also contains one atomic operation of our instrumentation (and one store in MPK). With the mean in place of the median, the shares are 1.9--6.1\% on the H100 and 3.9--12.3\% on the B200. MPK's step with the time stamps is at most 1.9\% (H100) and 2.7\% (B200) longer than the unchanged build's, against which MPK's largest shares would be 6.1\% and 12.3\%. The ranges of fence, barrier and hand-off values cover 4 to 24 result files (H100) and 2 to 6 (B200); the data do not support confidence intervals. A count of 0 wrong results is evidence, not proof, of an order. Our compilers predate PTX ISA 9.4, whose release fence for earlier reads of shared memory~\cite{ptxisa} we did not measure.

\section{Conclusion}

Between SMs, moving data is cheap and ordering it with a fence is expensive. On the H100, the usual fence costs more than three times a load from another SM's shared memory, and the release of a cluster barrier makes up 89--90\% of the barrier. On the B200, the fence with nothing to wait for is 2.5 to 2.6 times cheaper, while an atomic at L2 and, on average, a small hand-off through L2 take 1.26--1.30 times as long. In LLM decode on the H100, the notification of the critical hand-offs takes 1.3--6.0\% of a step in two megakernels, and cluster barriers take \mbox{7.8--9.9\%} of ClusterFusion's kernel. On the B200, whose faster memory shortens the step but not the hand-off through L2, the notification takes 3.9--11.9\%. These shares bound what hardware support for synchronization between SMs can gain, and the notification's bound grows with the memory rate. The cheaper forms of ordering that PTX offers remove most of the release's cost where they are correct. They fail where a block writes into another block's shared memory or writes a buffer again before an earlier read of it has finished. ClusterFusion contains two such cases, one hidden by its full barriers while no block falls behind and one in its weight pipeline, which a block barrier before each load removes. Inside a cluster, software can already pass small results by pushing them into the receiver's shared memory, 1.8~to~2.1 times faster than the fastest hand-off through L2 on the H100 and 2.1~to~2.4 times faster on the B200. It can also sum small integer vectors without cluster barriers, in 54--61\% less time on the H100 and 29--35\% less on the B200.

\bibliographystyle{IEEEtran}
\bibliography{refs}

\end{document}